%% file: Tangent_Optics_SciPost.tex
\documentclass[submission, Physcore,]{SciPost}
\usepackage[english]{babel}
\usepackage{amsmath,amssymb,bbm,mathrsfs,mathtools,multirow,diagbox,%
  graphicx,tabularx,comment,amsfonts,dsfont,lettrine,units,comment}

\usepackage{graphicx}
\usepackage{cases}
\usepackage{chngcntr}
\usepackage{braket}
\usepackage{nicefrac}
\usepackage{bm}
\usepackage{bbm}
\usepackage{array}
\newcolumntype{C}{>{$}c<{$}}
\usepackage{orcidlink}
\usepackage{overpic}
\usepackage[normalem]{ulem}
\newif\iftrackmain
\trackmaintrue
\definecolor{mainrevision}{HTML}{006657}

\hypersetup{colorlinks=true,linkcolor=magenta,citecolor=magenta,urlcolor=magenta}

\newenvironment{widetext}{}{}

\hypersetup{
    pdftitle={Anomalous topological optics of tangent fermions},
    pdfauthor={Adolfo G. Grushin},
    pdfkeywords={tangent,optics},
}

\makeatletter
\renewcommand*\env@matrix[1][*\c@MaxMatrixCols c]{%
  \hskip -\arraycolsep
  \let\@ifnextchar\new@ifnextchar
  \array{#1}}
\makeatother

\newif\ifslabappendix
\slabappendixtrue

\begin{document}

\begin{center}{\Large \textbf{
Anomalous topological optics of tangent fermions
}}\end{center}

\begin{center}
Adolfo G. Grushin\orcidlink{0000-0001-7678-7100}\textsuperscript{1,2,3*}
\end{center}

\begin{center}
\author{Adolfo G. Grushin\orcidlink{0000-0001-7678-7100}}
{\bf 1} {Donostia International Physics Center, P. Manuel de Lardizabal 4, 20018 Donostia-San Sebastian, Spain}\\
{\bf 2} {IKERBASQUE, Basque Foundation for Science, Maria Diaz de Haro 3, 48013 Bilbao, Spain}\\
{\bf 3} Univ. Grenoble Alpes, CNRS, Grenoble INP, Institut Neel, 38000 Grenoble, France
\date{\today}
\\
*grushin@dipc.org
\end{center}

\begin{center}
\today
\end{center}


\section*{Abstract}
{\bf
Tangent fermions regularize Weyl and Dirac Hamiltonians avoiding the fermion doubling theorem by violating the locality of the action.
They are useful to simulate efficiently the anomalous surfaces of topological materials with an odd number of Dirac or Weyl fermions.
The existence of tangent fermions suggests that they quantize response functions at values forbidden by
the fermion doubling theorem.
Here we show that this is indeed the case focusing on two examples.
First, the two-dimensional optical Hall conductivity of gapped tangent-Dirac
fermions is quantized to $e^2/2h$ at low frequencies, confirming their half-Chern number. We provide an analytical expression that captures this response at all frequencies.
Second, we use numerics and analytics to show that the trace of the injection current response tensor of a three-dimensional tangent-Weyl fermion is quantized to $-i\pi e^3/h^2$ at every frequency above the Pauli threshold.
Both responses are forbidden by the fermion doubling theorem.
Lastly, we introduce a multi-band, or multifold, generalization of tangent fermions, and showcase that it also responds anomalously.
We discuss implications of these results, including a fractionally quantized Casimir effect, and the quantization of four-dimensional surface-state transport.
}

\vspace{10pt}
\noindent\rule{\textwidth}{1pt}
\tableofcontents\thispagestyle{fancy}
\noindent\rule{\textwidth}{1pt}
\vspace{10pt}

\section{Introduction}
\label{sec:introduction}

Topological and geometrical properties of quantum materials have an imprint in optical responses~\cite{Mareview2021}, 
but {only a few are} determined by topological invariants~\cite{Hill_2011,Maciejko2010,Tse2010,Tse2011,Souza2000,Tran2017,deJuan17,Pozo2019,Jankowski2024}.
In two spatial dimensions ($d=2$), the optical Hall conductivity $\sigma_{xy}(\omega)$ 
of insulators is quantized at low frequency ($\omega\to 0$) to be an integer, the Chern number $C$, in units of $e^2/h$~\cite{Thouless1982}. 
Gapped Dirac cones at the surfaces of three-dimensional topological insulators realize an anomalous half-quantization $\sigma_{xy}(\omega\to 0) = e^2/2h$ due to the topological magnetoelectric effect~\cite{Qi2008,Essin2009,Tse2010,Maciejko2010}. 
There is encouraging evidence for half-quantization through optical Kerr and Faraday measurements~\cite{Wu1124,Tokura2016,Shuvaev2016,Dziom:2017uh},
although deviations observed when compared to quantized transport~\cite{Tagay2024} motivate further study.

A second example of quantization is the quantization of the longitudinal injection current in three-dimensional ($d=3$) Weyl semimetals~\cite{deJuan17}. 
The injection current is a DC current in response to an oscillating, circularly polarized electric field, i.e. a circular photogalvanic effect\footnote{The second-order circular photogalvanic effect is {determined by the injection current only} in time-reversal invariant systems. See Refs.~\cite{Mareview2021,Juan2020} for a discussion.}.
It is a second-order response in powers of the electric field, unlike the quantum Hall effect, which is a linear response.
Crystals that lack roto-inversion symmetries (chiral crystals for short) can produce an injection current perpendicular to the plane of polarization, aligned with respect to the wave-propagation vector.
The strength of such longitudinal current is determined by the trace of the injection current response tensor, $\beta(\omega)$. 
In Weyl semimetals~\cite{Armitage2018}, a single Weyl node, a two-fold nodal band degeneracy, quantizes $\beta(\omega)$ to {$-C_1\beta_0$, where $\beta_0=i\pi e^3/h^2$ and $C_1$ is the outward Berry flux of the lower band through a surface enclosing the active node, in units of $2\pi$}~\cite{deJuan17}.
In clean lattice models of chiral topological metals,  $\beta(\omega)$ is quantized only within a frequency window~\cite{deJuan17,Flicker2018}.
However, the presence of other trivial bands~\cite{deJuan17,Flicker2018}, electron-electron interactions~\cite{Avdoshkin2020,Grushin2020a} and disorder~\cite{deJuan17,Konig2017,Wu2024} remove the quantization of $\beta(\omega)$.
Disorder is the main effect hindering quantization in the candidate materials RhSi and CoSi, which only show a close-to-quantized circular photogalvanic effect~\cite{Flicker2018,Rees:2020jp,Ni:2021cta,Ni:2020uu}, 
consistent with what is expected from theory at that Fermi energy~\cite{Flicker2018,Ni:2021cta,Ni:2020uu}.
Measuring difference-frequency generation can circumvent disorder effects~\cite{Juan2020}, but exact quantization is still to be directly observed.

In this work, we are interested in $\sigma_{xy}(\omega)$ and $\beta(\omega)$ because the magnitude of these responses is directly tied to the fermion-doubling theorem~\cite{NielNino81a,Nielsen1981B}.
In two dimensions this theorem ensures that there are at least two Dirac fermions in the Brillouin zone.
Their existence enforces the zero frequency, DC, Hall conductivity $\sigma_{xy}(\omega\to 0)$ to be quantized to an integer in units of $e^2/h$ for a band insulator on a two-dimensional lattice. 
$\sigma_{xy}(\omega\to 0)$ can only be anomalously quantized to half-integers if such an insulator lives at the surface of a three-dimensional bulk, and has an odd number of Dirac cones.
Such a theory cannot be defined as a local Hamiltonian on the lattice.
Thus, for insulators in $d=2$, fermion doubling implies that $\sigma_{xy}(\omega\to 0)=ne^2/h$ with $n\in \mathbb{Z}$.

Similarly, in three dimensions, the fermion-doubling theorem ensures that there are always pairs of Weyl nodes of opposite charge in the Brillouin zone.
The theorem then implies that there exists a frequency after which $\beta(\omega)$ vanishes.
The reason is that, at sufficiently high frequency, all Weyl nodes contribute to $\beta(\omega)$, with an equal number of positive and negative topological charges, which cancel each other.
Thus, in $d=3$, fermion doubling implies that $\beta(\omega\to\infty)=0$.

Based on early work by Stacey~\cite{Stacey82}, a series of recent works have studied a regularized version of a two-dimensional gapless Dirac 
fermion~\cite{DonisVela2023,Beenakker2023,Zakharov2024,Zakharov2024b,Vela2024,Vela_2025}, dubbed tangent fermions, that avoids fermion doubling~\cite{NielNino81a,Nielsen1981B}.
Tangent fermions avoid the doubling theorem because their Hamiltonian
\begin{equation}
	\label{eq:tangentgen}
    h(\mathbf{k})= \sum^{d}_{a=x,y,\cdots}2t\tan\left(\dfrac{k_a}{2}\right)\sigma_a,
\end{equation}
breaks the theorem's assumption of locality~\cite{NielNino81a,Nielsen1981B,Stacey82}.
Here $t$ is a real parameter and the sum over $a$ runs over $x,y$ when $d=2$ and $x,y,z$ when $d=3$, with $\sigma_i$ representing Pauli matrices.
Close to $\mathbf{k}=(0,0,0)\equiv \Gamma$, this Hamiltonian describes a single linearly dispersing, gapless Dirac cone in $d=2$~\cite{Beenakker2023}, or a single Weyl cone in $d=3$~\cite{Stacey82}.

The Hamiltonian in Eq.~\eqref{eq:tangentgen} can be formulated locally on a real-space lattice, provided that we solve a generalized eigenvalue problem $H\psi=EP\psi$, instead of the usual Schr\"odinger equation~\cite{Beenakker2023}.
This transformation is advantageous to simulate efficiently a single Dirac surface state at the surface of a $d=3$, $\mathbb{Z}_2$ topological insulator in class AII~\cite{Vela2024}.
%

%
Refs.~\cite{DonisVela2023,Beenakker2023,Zakharov2024,Zakharov2024b,Vela2024,Vela_2025,Zakharov2026a,zakharov2026} show that tangent fermions capture several properties of a single massless Dirac fermion at the Fermi level, including Klein tunneling, and edge-state propagation. 
Tangent fermions in $d=1$ in the presence of interactions also behave differently to usual 1D wires~\cite{Zakharov2024}.
Here we ask, do tangent fermions in $d=2$ and $d=3$ quantize optical responses in ways explicitly prohibited by the fermion doubling theorem?
If so, how do these anomalous properties carry over to arbitrarily high energies?

To answer these questions we calculate the observables that rely on the doubling theorem to be quantized. 
Finding that $\sigma_{xy}(\omega\to 0)$ is not quantized to an integer times $e^2/h$ in $d=2$, or that
$\beta(\omega\to \infty)\neq 0$ in $d=3$, would support that the eigenstates of Eq.~\eqref{eq:tangentgen} capture the anomaly of not having a doubler.
The purpose of this work is to show that this is indeed the case.

While perhaps this would have been the natural guess, it is not by any means guaranteed.
Different choices of regularization of Dirac and Weyl fermions can result in different physical properties, including different topological and anomalous properties.
A striking example is the bulk-boundary correspondence of Dirac and Weyl fermions in continuum theories~\cite{Tauber2022,Onuki2024}.

In Section \ref{sec:sigmaxy} we show that the low-frequency optical conductivity $\sigma_{xy}(\omega\to 0)$ is quantized to half-integers for gapped tangent-Dirac fermions.
We also provide an analytical expression that captures the full frequency response.
Section \ref{sec:CPGE} shows that in three dimensions the longitudinal circular photogalvanic effect of spin-1/2 tangent-Weyl fermions is quantized to $\beta(\omega)=-\beta_0$ for $\hbar\omega>2|\mu|$, with $\mu$ measured from the node.
We derive this result analytically in Appendix \ref{sec:appBerry}.

In Section \ref{sec:CPGEc} we generalize tangent fermions beyond spin-$1/2$, to higher-spin, a concept we call tangent-multifold fermions.
Tangent-multifold fermions generalize multifold fermions in crystals, which are three-dimensional protected crossings of multiple bands that carry a topological charge, typically larger than one~\cite{manes2012,Berneviglecture,BradlynEA17,Chang2017,Tang2017,Bouhon2017,KramersWeyl}.
Because these are also subject to the fermion doubling theorem and appear in pairs, their tangent version also displays an anomalous circular photogalvanic effect where $\beta(\omega\to \infty)\neq 0$.
However, in the tangent multifold case, we find that the high-frequency limit is generically nonzero, but need not be quantized, unlike for tangent-Weyl fermions.
Finally, in Section \ref{sec:conc}, we comment on possible uses and physical consequences of these results, 
including a fractionally quantized Casimir effect, and the quantization of four-dimensional non-linear surface-state transport.

\begin{figure}
    \centering
    \includegraphics[width=\columnwidth]{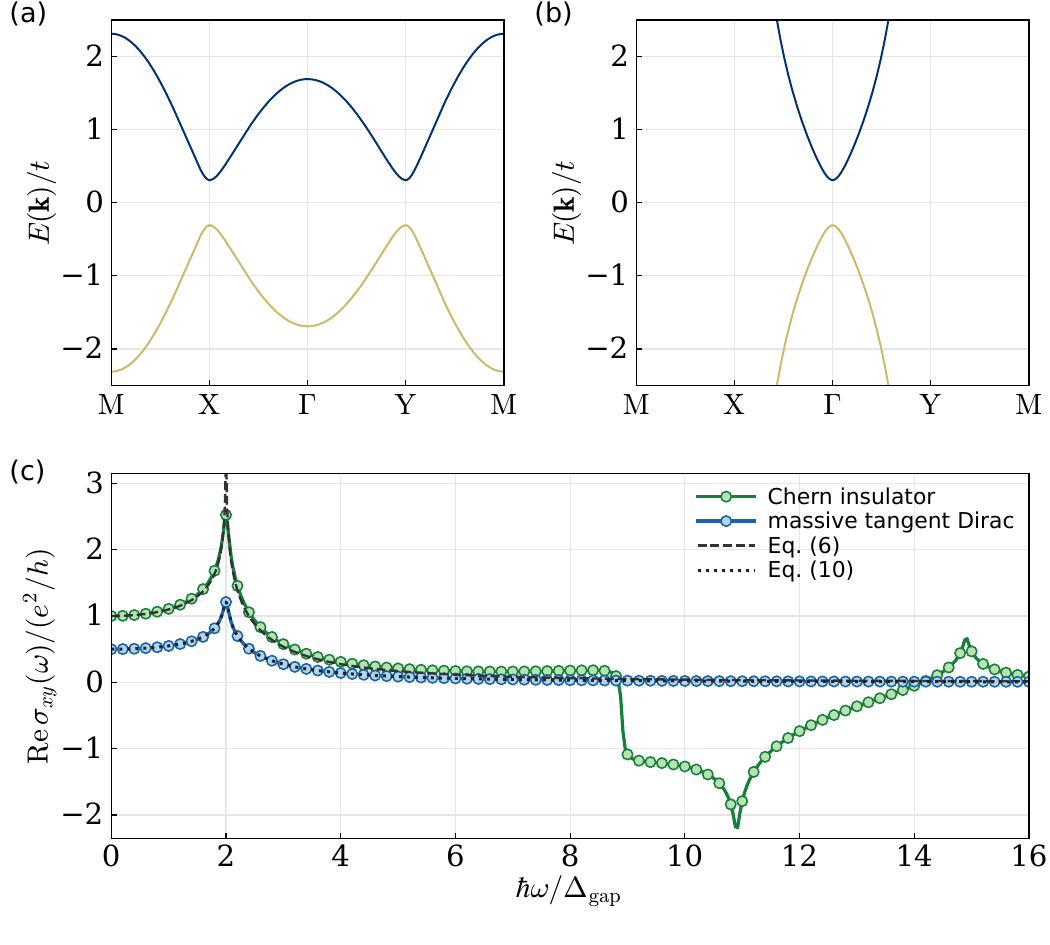}
    \caption{Band structure and optical Hall conductivity for (a) the Chern insulator, Eq.~\eqref{eq:CI}, and (b) the massive tangent Dirac fermion, Eq.~\eqref{eq:tangentDirac}. The masses are $M/t=0.31$ in (a) and $m_D/t=0.31$ in (b), giving the same minimum direct gap $2\Delta_{\rm gap}=0.62t$. The tangent spectrum diverges on the zone boundary. (c) Real part of the Hall conductivity at $T=0$ and $\mu=0$. The green and blue circles joined by lines are Brillouin-zone integrals on a $2048\times2048$ midpoint mesh with energy broadening $\delta=0.01t$. The dashed line shows the clean two-cone approximation for the Chern insulator, Eq.~\eqref{eq:ACCI} with $C=1$. The dotted line shows the real part of the exact tangent-Dirac result, Eq.~\eqref{eq:tangentHallAC}, with $\delta=0.01t$.}
    \label{fig:sigmaxy}
\end{figure}

\section{Half-quantized optical Hall conductivity}
\label{sec:sigmaxy}

The optical Hall conductivity at frequency $\omega$ can be calculated via the Kubo formula~\cite{Mahan1990}.
For the off-diagonal response ($i=x$, $j=y$) of the models below, the clean response at real frequency $\omega>0$ is
\begin{equation}
    \label{eq:sigma}
    \mathrm{Re}\,\sigma_{ij}(\omega)=
    \frac{e^2}{A\omega}\lim_{\delta\to0^+}\mathrm{Re}
    \sum_{\mathbf{k},m\ne n}
    \frac{i\,\mathrm{Tr}[v_i P_n v_j P_m]\, f^{\mathbf{k}}_{nm}}
         {\hbar\omega+E_{\mathbf{k},mn}+i\delta}.
\end{equation}
Here $v_i=\hbar^{-1}\partial_{k_i}h(\mathbf{k})$ is the velocity operator, $P_n=|n\rangle\langle n|$ projects onto band $n$, and $A$ is the sample area.
We use $E_{\mathbf{k},mn}=E_{\mathbf{k},m}-E_{\mathbf{k},n}$ and $f^{\mathbf{k}}_{nm}=f^{\mathbf{k}}_n-f^{\mathbf{k}}_m$, with Fermi occupations evaluated at chemical potential $\mu$. The positive energy broadening $\delta$ selects the retarded response.

We begin by reviewing the optical Hall conductivity of a representative Chern insulator.
To this end consider the Hamiltonian known as the Qi-Wu-Zhang~\cite{QWZ2006} or half-BHZ~\cite{Bernevig2006} model:
\begin{equation}
    \label{eq:CI}
    h_{\mathrm{CI}}(\mathbf{k})= t\sin(k_x)\sigma_x+t\sin(k_y)\sigma_y
    +\big[t(\cos k_x+\cos k_y)-M\big]\sigma_z.
\end{equation}
This Hamiltonian realizes a Chern insulator.
Considering $\sigma_i$ as a spin-degree of freedom, this model breaks time-reversal symmetry $\mathcal{T}=-i\sigma_y K$, where $K$ denotes complex conjugation. It preserves inversion, implemented by $\mathcal{I}=\sigma_z$.
When $|M/t|>2$, the Chern number of the lowest band is $C=0$.
In contrast, when $0<M/t<2$ the Chern number changes to $C=1$, while when $-2<M/t<0$ the Chern number is $C=-1$.
We show the band structure for $M/t=0.31$ in Fig.~\ref{fig:sigmaxy}(a).

The Chern number determines the Hall conductivity at zero frequency, by an integral of the Berry curvature over the Brillouin Zone~\cite{Thouless1982}.
Any two-band model, such as Eq.~\eqref{eq:CI}, can be written in the form $h(\mathbf{k}) = \mathbf{d}_\mathbf{k} \cdot \sigma+\epsilon_0(\mathbf{k})\sigma_0$. The Berry curvature of its eigenstates is~\cite{QWZ2006,Xiao2010}
\begin{equation}
	\label{eq:Berrygen}
\Omega_{ab}(\mathbf{k}) =
\mp\frac{{\mathbf{d}}_\mathbf{k}}{2|\mathbf{d}_\mathbf{k}|^3} \cdot \left( \frac{\partial {\mathbf{d}}_\mathbf{k}}{\partial k_a} \times \frac{\partial {\mathbf{d}}_\mathbf{k}}{\partial k_b} \right),
\end{equation}
where 
the upper (minus) sign applies to the upper band and the lower (plus) sign to the occupied band, with $a,b\in\{x,y\}$.
Integrating it over the Brillouin Zone one obtains~\cite{QWZ2006}
\begin{equation}
    \label{eq:DCCI}
    \sigma_{xy}(\omega\to 0)= \dfrac{e^2}{\hbar}\int_{BZ} \dfrac{d^2 k}{(2\pi)^2}\Omega_{xy}(\mathbf{k})= C\dfrac{e^2}{h}.
\end{equation}
For the chosen parameters the smallest direct gaps occur at $X=(\pi,0)$ and $Y=(0,\pi)$. Each massive Dirac cone gives the same leading low-energy contribution. In the Dirac approximation their sum has the frequency dependence~\cite{Hill_2011,Grushin2012,Rodriguez-Lopez2014}
\begin{equation}
    \label{eq:ACCI}
    \mathrm{Re}\,\sigma_{xy}^{\rm Dirac}(\omega)=
    C\frac{e^2}{h}\frac{\Delta_{\rm gap}}{\hbar\omega}
    \ln\left|\frac{2\Delta_{\rm gap}+\hbar\omega}
                       {2\Delta_{\rm gap}-\hbar\omega}\right|,
\end{equation}
where $C=1$ for the two cones together and $2\Delta_{\rm gap}=2M$ is the minimum direct gap. The lattice calculation in Fig.~\ref{fig:sigmaxy}(c) approaches $e^2/h$ at low frequency. The finite broadening rounds the logarithmic threshold at $\hbar\omega=2\Delta_{\rm gap}$. At higher frequencies the lattice response changes sign as transitions away from $X$ and $Y$ contribute. The features near $\hbar\omega/\Delta_{\rm gap}=10.9$ and $14.9$ coincide with the direct transition energies $2(2t-M)$ at $\Gamma$ and $2(2t+M)$ at the zone corner, respectively.

We can contrast these known results with the optical Hall conductivity of a gapped version of the $d=2$ tangent Dirac fermion defined by the Hamiltonian
\begin{equation}
	\label{eq:tangentDirac}
    h_{\mathrm{tD}}(\mathbf{k})= 2t\tan\left(\dfrac{k_x}{2}\right)\sigma_x+2t\tan\left(\dfrac{k_y}{2}\right)\sigma_y+m_D\sigma_z
\end{equation}
Compared to Eq.~\eqref{eq:tangentgen}, we have introduced the real (mass) parameter $m_D$. 
When $m_D\neq 0$ the tangent Dirac fermion becomes gapped, or massive.
Eq.~\eqref{eq:tangentDirac} shares the same symmetries as 
the Qi-Wu-Zhang Chern insulator model Eq.~\eqref{eq:CI}~\cite{QWZ2006}.
Its spectrum is shown in Fig.~\ref{fig:sigmaxy}(b) for $m_D/t=0.31$.

We now compute the optical Hall conductivity of the tangent-Dirac fermion.
For the massive tangent Dirac fermion the Berry curvature Eq.~\eqref{eq:Berrygen} is analytical, and equals
\begin{equation}
    \Omega_{xy}(\mathbf{k})=  \dfrac{t^2 m_D \sec ^2\left(\frac{k_x}{2}\right) \sec^2\left(\frac{{k_y}}{2}\right)}{
        2\left(4t^2\sum_{a=x,y}\tan^2\left(\frac{k_a}{2}\right)+m_D^2\right)^{3/2}}
\end{equation}
To evaluate the Kubo integral, set $q_a=2t\tan(k_a/2)$ for $a=x,y$. This maps the open Brillouin zone onto $\mathbb{R}^2$. The two factors of $t\sec^2(k_a/2)$ cancel the Jacobian, giving
\begin{equation*}
    \Omega_{xy,-}(\mathbf{k})\,d^2k
      =\frac{m_D}{2E^3}\,d^2q,\qquad E=\sqrt{q^2+m_D^2}.
\end{equation*}
In the DC limit, Eq.~\eqref{eq:DCCI} therefore gives
\begin{equation}
    \label{eq:halfCI}
    \sigma_{xy}(0)=\frac{e^2}{h}\int_{|m_D|}^\infty
        \frac{m_D}{2E^2}\,dE
        =\frac{\operatorname{sgn}(m_D)}{2}\frac{e^2}{h}.
\end{equation}
For the tangent Dirac fermion the transition energy is $2E$. The retarded Hall kernel multiplies the occupied-band Berry curvature by $4E^2/[4E^2-(\hbar\omega+i\delta)^2]$, with $\delta\to0^+$ in the clean limit. Using $q\,dq=E\,dE$ then gives the full complex Hall conductivity at $T=0$ and $|\mu|<|m_D|$,
\begin{equation}
    \label{eq:tangentHallAC}
    \begin{aligned}
    \frac{\sigma_{xy}(\omega)}{e^2/h}
    &=2m_D\int_{|m_D|}^\infty\frac{dE}{4E^2-(\hbar\omega+i\delta)^2}\\
    &=\frac{m_D}{2(\hbar\omega+i\delta)}
       \ln\!\left(\frac{2|m_D|+\hbar\omega+i\delta}
                        {2|m_D|-\hbar\omega-i\delta}\right).
    \end{aligned}
\end{equation}
The logarithm is taken on the retarded branch. As $\delta\to0^+$ its real-frequency boundary value gives Eq.~\eqref{eq:ACCI} for the real part at every frequency, with $\Delta_{\rm gap}=|m_D|$ and $C=\operatorname{sgn}(m_D)/2$. For $\hbar\omega>2|m_D|$ the logarithm also acquires an imaginary part $+\pi$. Figure~\ref{fig:sigmaxy}(c) compares the real part of Eq.~\eqref{eq:tangentHallAC} with an independent integration over lattice momenta.

The singular nature of the tangent Hamiltonian Eq.~\eqref{eq:tangentDirac} at the Brillouin-zone boundaries allows it to evade the requirements for the Chern number to be an integer~\cite{nakahara18}.
Our results confirm that the $d=2$ massive tangent Dirac fermion behaves at all frequencies as a single gapped Dirac fermion, unlike a Chern insulator.

\section{Anomalously quantized trace of the injection current response tensor}
\label{sec:CPGE}
\begin{figure}
    \centering
    \begin{overpic}[width=\columnwidth,percent]{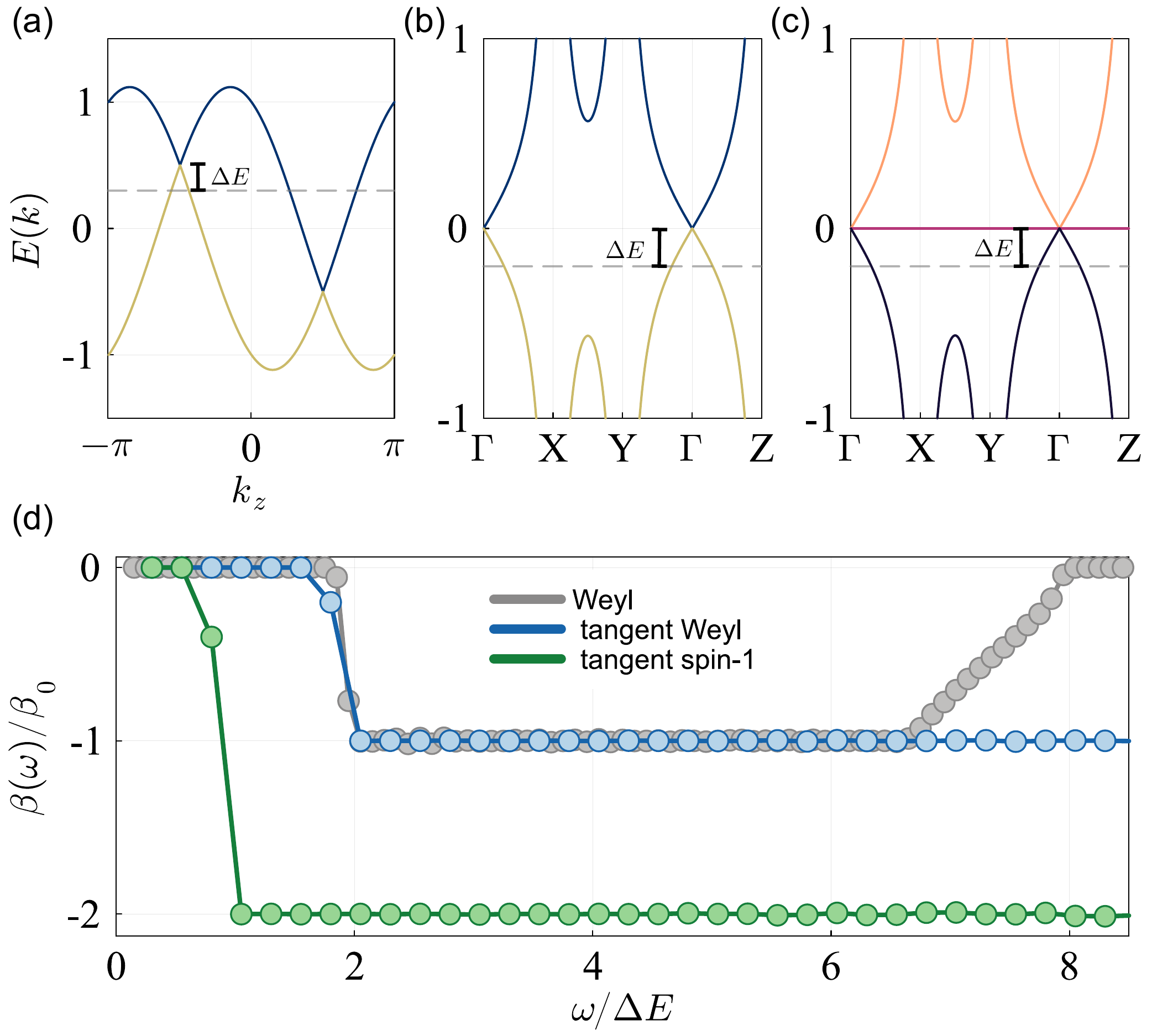}
        \put(20.1,47.2){\makebox[0pt][r]{$-$}}
        \put(47,0.1){\color{white}\rule{0.15\columnwidth}{0.039\columnwidth}}
        \put(54.1,1.45){\makebox[0pt][c]{\resizebox{0.108\columnwidth}{!}{$\hbar\omega/\Delta E$}}}
    \end{overpic}
    \caption{Quantization of the trace of the injection current response tensor, $\beta(\omega)$ for a lattice Weyl fermion model compared to tangent-Weyl and tangent spin-1
    fermions. (a) Lattice Weyl fermion band structure of the model Eq.~\eqref{eq:chiralWeyl}. The parameters are $M/t=2$, $\gamma/t=0.5$. The dashed line marks the physical Fermi level $\mu/t=+0.3$. The path runs from $k_z=+\pi$ to $-\pi$. A Weyl node is located at an energy $\Delta E/t = 0.2$ from the Fermi energy.
	(b) Tangent-Weyl fermion band structure of the model Eq.~\eqref{eq:tangentWeyl} with a single Weyl fermion at $\Gamma$, with $t=0.2$. 
    (c) Tangent-spin-1 fermion band-structure, of the model Eq.~\eqref{eq:tangent-spin-1} with a single spin-1 fermion at $\Gamma$, with $t=0.2$.
	The dashed lines in (b) and (c) mark $\mu=-0.2$, measured from the crossing at zero energy. In each panel $\Delta E$ is the distance from the Fermi level to the nearest node. The horizontal scale in (d) is $\hbar\omega/\Delta E$.
    (d) $\beta(\omega)$, for the models leading to (a), (b) and (c) calculated at zero temperature. 
	With $\beta_0=i\pi e^3/h^2$, the tangent-Weyl and tangent spin-1 plateaus are $-\beta_0$ for $\hbar\omega>2\Delta E$ and $-2\beta_0$ for $\hbar\omega>\Delta E$, respectively.
    In contrast, for a conventional Weyl semimetal $\beta(\omega)$ is only quantized over the frequency window 
    where only one of the two Weyl nodes is optically active. 
	This window spans $\approx 5\Delta E$ for the choice of parameters in (a).
	}
    \label{fig:CPGE}
\end{figure}

In clean, gyrotropic materials, circularly polarized light induces a current density linearly increasing with time known as the injection current~\cite{Sipe2000}
\begin{equation}\label{eq:injection}
\dfrac{d j_a}{dt} = \beta_{ab}(\omega) \left[\mathbf{E}(\omega)\times \mathbf{E}^{*}(\omega)\right]_{b},
\end{equation}
where $a,b\in\{x,y,z\}$. We use the field ordering $\mathbf E(\omega)\times\mathbf E^*(\omega)$ and $\epsilon_{xyz}=+1$ throughout.
The current is proportional to the square of the electric field $\mathbf{E}(\omega)=\mathbf{E}^{*}(-\omega)$, oscillating at frequency $\omega$.\footnote{This expression is obtained in the time domain corresponding to the difference frequency of two electric fields.
When this difference is taken to zero, keeping their sum $\omega$ fixed, we obtain Eq.~\eqref{eq:injection}, see Eq.~(1) in Ref.~\cite{Juan2020}.}

For times smaller than a typical scattering time $\tau$ the injection current grows linearly in time, and relaxes to a DC current response proportional to $\tau$ at large times.
The injection current is the only component of the circular photogalvanic effect in time-reversal invariant systems.
In materials that break time-reversal symmetry it is accompanied by a DC circular shift current, which oscillates out-of-phase and can be measured separately~\cite{Juan2020}.
The injection current response tensor, $\beta_{ab}(\omega)$, can be written as~\cite{Sipe2000}
\begin{eqnarray}
	\label{eq:betaij}
\beta_{ab}(\omega)\!=\!\!\dfrac{\pi e^3}{\hbar V}\epsilon_{bcd}  \sum_{\mathbf{k},n,m} f^{\mathbf{k}}_{nm} \Delta^a_{\mathbf{k},mn} r^c_{\mathbf{k},nm} r^d_{\mathbf{k},mn} \delta(E_{\mathbf{k},mn}-\hbar\omega)
\end{eqnarray}
where summation over $c$ and $d$ is implied.
It is expressed in terms of the sample's volume $V$, and the band and distribution-function  differences, $E_{\mathbf{k},nm}$ and $f^{\mathbf{k}}_{nm}$, respectively, already encountered in Eq.~\eqref{eq:sigma}.
Here $\mathbf{r}_{\mathbf{k},nm} = i \left<n|\partial_{\mathbf{k}}|m\right>$ is the Berry connection, and $\Delta^a_{\mathbf{k},nm} = \partial_{k_a}E_{\mathbf{k},nm}/\hbar$. 
All numerical results in this section are obtained at zero temperature by choosing states to be either fully empty or occupied via the Fermi functions, implying $f^{\mathbf{k}}_{n}=0,1$. Increasing temperatures will result in broader features~\cite{Ni:2021cta,Ni:2020uu}, an effect that can be minimized by choosing the temperature lower than the minimal inter-band transition threshold.
The tensor $\beta_{ab}(\omega)$ can be also measured by shining two lasers at close, but different frequencies, a convenient option to circumvent non-universal, $\tau$-dependent contributions~\cite{Juan2020}.

Next, we compare the frequency dependency of the trace, $\beta(\omega) \equiv {\rm Tr}\left(\beta_{ab}(\omega)\right)$, for three different models of chiral fermions. 

\subsection{Weyl fermions\label{sec:CPGEa}}
To illustrate the phenomenology behind the quantization of the frequency dependent trace of the response tensor, $\beta(\omega)$, 
we review its calculation for a two-band lattice model with two Weyl fermions separated in energy, which we used in Ref.~\cite{deJuan17}
 \begin{eqnarray}
    \nonumber
    h_{\mathrm{Weyl}}(\mathbf{k})&=& t\sin(k_x)\sigma_x+t\sin(k_y)\sigma_y\\
     &+&(M-t\cos(k_x)-t\cos(k_y)-t\cos(k_z))\sigma_z\nonumber\\
    \label{eq:chiralWeyl}
     &+&\gamma \sin(k_z)\sigma_0. 
\end{eqnarray}
Fig.~\ref{fig:CPGE}(a) shows the band structure when $M/t=2$ and $\gamma/t=0.5$. 
This model breaks time-reversal symmetry and inversion allowing for two Weyl cones to exist separated in energy and momentum. 
{The occupation is $f_n=\Theta(\mu-E_n)$ with $\mu=+0.3t$. Equivalently, the numerical calculation shifts the Hamiltonian by $-\mu\sigma_0$ and fills all negative-energy states. The node at $k_z=+\pi/2$ has energy $+0.5t$, a distance $\Delta E=0.2t$ above the Fermi level. Its partner at $k_z=-\pi/2$ has energy $-0.5t$, a distance $4\Delta E$ below it.

The trace $\beta(\omega)$, as obtained in Ref.~\cite{deJuan17}, is shown in Fig.~\ref{fig:CPGE}(d) in gray.
At frequencies $\hbar\omega \lesssim 2\Delta E $ the delta function in Eq.~\eqref{eq:betaij} does not pick up any transition, and leads to $\beta(\omega)=0$.
Once the resonant surface around the $k_z=+\pi/2$ node is fully optically active, the gray curve reaches $\beta(\omega)=-\beta_0$.
Near $\hbar\omega=7\Delta E$ transitions around the opposite node begin to contribute. The trace approaches zero as their Berry flux cancels that of the first node~\cite{deJuan17}.

We see that $\beta(\omega)$ remains quantized to $-\beta_0$ over a frequency window whose width is set by the Weyl node's separation in energy, $\approx 5\Delta E$ for the parameters in Fig.~\ref{fig:CPGE}(a).
Following Refs.~\cite{deJuan17,Flicker2018} we recall how this occurs for two-band systems.
The Dirac delta function in Eq.~\eqref{eq:betaij} reduces the trace $\beta(\omega)$ to a momentum-space integral over a surface, $S_{12}$, of optically allowed transitions between the two bands~\cite{deJuan17}.
This integral can be expressed as an integral of the Berry curvature of one of the bands over $S_{12}$~\cite{deJuan17,Flicker2018}
\begin{equation}
	\label{eq:betaberry}
\beta(\omega)=-\frac{i\beta_0}{2\pi}\int_{S_{12}}\vec R_{12}\cdot d\vec S=-\frac{\beta_0}{2\pi}\int_{S_{12}}\vec\Omega_1\cdot d\vec S,
\end{equation}
where we used $R^j_{nm} =  \epsilon_{jkl}r^k_{nm} r^l_{mn}$  to express the Berry curvature vector of band $n$ as
$\Omega^c_{n}  = \frac{1}{2}\epsilon^{cab}\Omega_{ab,n} = i  \sum_{m\neq n} R^c_{nm}$.
We orient $d\vec S$ toward increasing transition energy $E_2-E_1$. For a closed surface enclosing a single node, the outward flux of the lower band is $2\pi C_1$, giving $\beta(\omega)=-C_1\beta_0$. At $k_z=+\pi/2$ the linearized velocity matrix has positive determinant, so $C_1=+1$ for the active node in Fig.~\ref{fig:CPGE}(a)~\cite{Z2Pack,Armitage2018}.

%
As the frequency is increased, $\beta(\omega)$ vanishes when the surface $S_{12}$ encloses both Weyl nodes.
Because of the fermion doubling theorem, the two Weyl nodes have opposite monopole charges, mutually canceling their contributions to $\beta(\omega)$.
Hence, from the results of Ref.~\cite{deJuan17}, summarized here, it follows that in a lattice model satisfying the doubling theorem $\beta(\omega\to\infty)\to 0$.
This cancellation does not occur for tangent fermions, as we will now show.

\subsection{Tangent-Weyl fermions\label{sec:CPGEb}}

We now compare the above results with a tangent-Weyl fermion model defined as
\begin{equation}
	\label{eq:tangentWeyl}
    h_{\mathrm{tW}}(\mathbf{k})= \sum_{a=x,y,z}2t\tan\left(\dfrac{k_a}{2}\right)\sigma_a.
\end{equation}
The tangent-Weyl model breaks inversion and preserves spinful time reversal $\mathcal T=-i\sigma_y K$. Both the tangent coefficients and the Pauli matrices reverse sign under time reversal. Its two bands have energies $\pm E(\mathbf k)$ relative to the node.
The band structure along different momentum paths is shown in Fig.~\ref{fig:CPGE}(b) for $t=0.2$.
There is a single linear Weyl crossing around the Brillouin zone center $\mathbf{k}=0$.
The dashed line in Fig.~\ref{fig:CPGE}(b) is at $\mu=-0.2$ relative to the node, so $\Delta E=|\mu|=0.2$.

Computing the trace $\beta(\omega)$ results in the blue line shown in Fig.~\ref{fig:CPGE}(d).
For $\hbar\omega>2|\mu|$ the trace is quantized to $\beta(\omega)=-\beta_0$, as expected for a Weyl cone~\cite{deJuan17}.
This quantization does not decay to zero as the frequency is increased, 
in contrast to our lattice Weyl model Eq.~\eqref{eq:chiralWeyl}, which led to the gray line in Fig.~\ref{fig:CPGE}(d).
This result confirms that even at large frequencies the eigenstates of the tangent-Weyl Hamiltonian, Eq.~\eqref{eq:tangentWeyl} 
behave anomalously as a single Weyl cone.

We provide an analytical derivation of quantization in Appendix \ref{sec:appBerry}.
In simple terms, for $\hbar\omega>2|\mu|$, the surface $S_{12}$ contributing to Eq.~\eqref{eq:betaberry} is defined by interband transitions
around the single tangent-Weyl fermion at $\Gamma$.
The Berry flux through it is quantized, and thus the injection current response tensor trace remains quantized to $-\beta_0$ at every frequency above threshold.
In contrast, for the Weyl case in the previous section, the trace $\beta(\omega)$ vanishes at sufficiently high frequency since $S_{12}$ always encloses both Weyl nodes.

\subsection{Tangent three-fold fermions\label{sec:CPGEc}}

\begin{figure}
    \centering
    \includegraphics[width=\columnwidth,trim=0 467bp 0 0,clip]{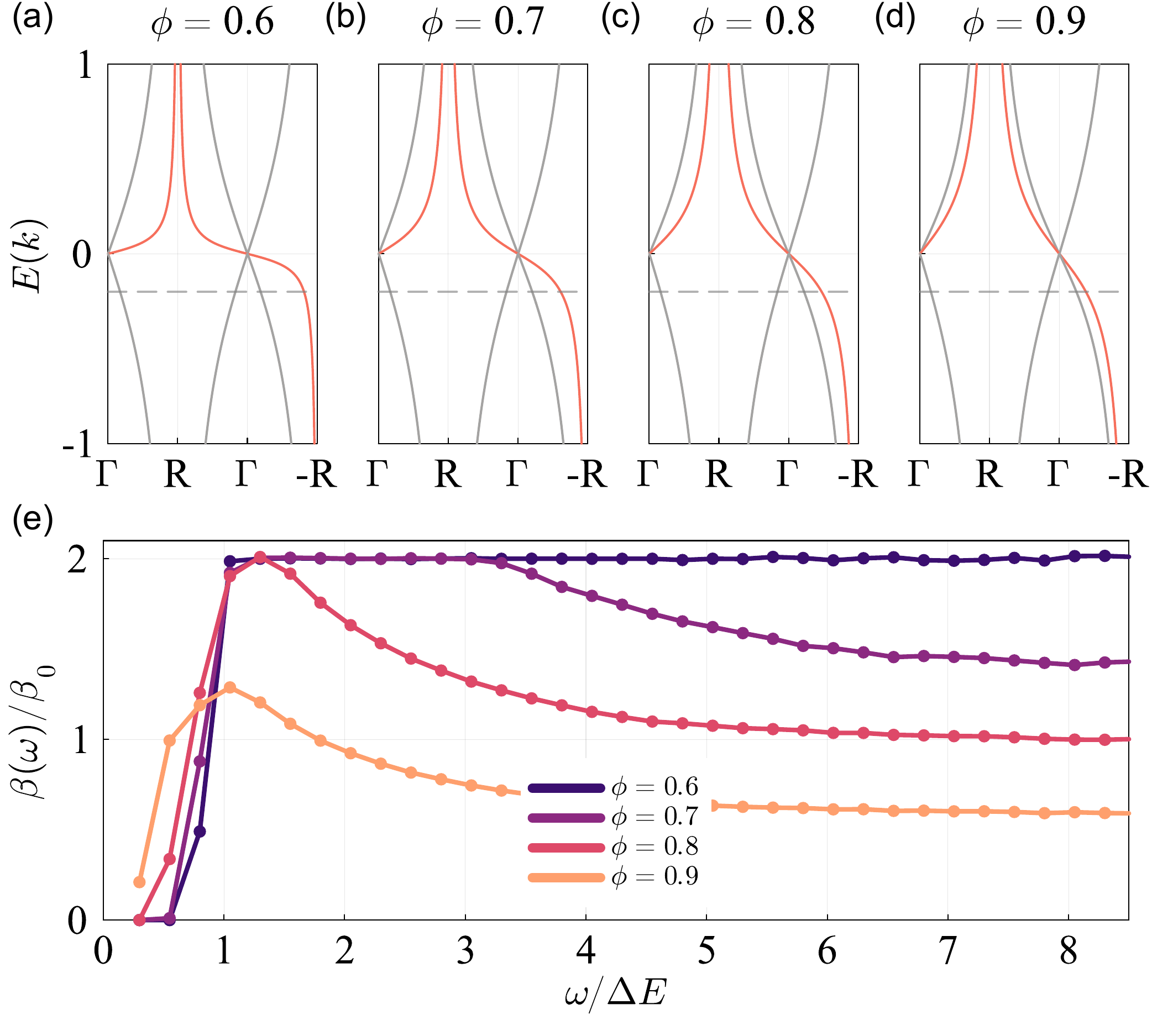}\par
    \includegraphics[width=\columnwidth]{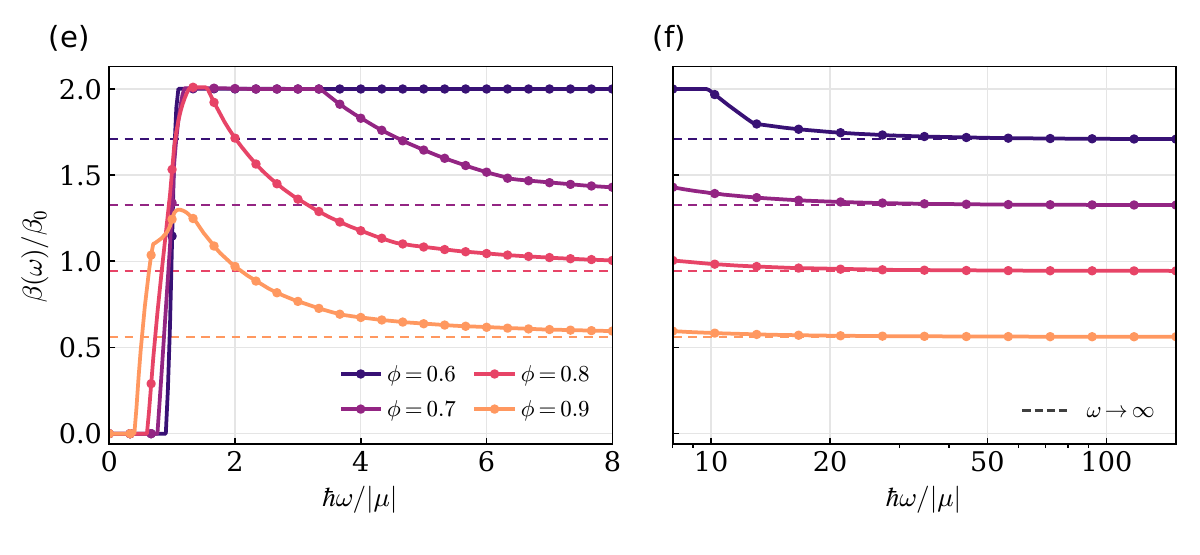}
    \caption{Fate of quantization of the trace of the injection current tensor, $\beta(\omega)$ for a tangent three-fold fermion beyond the rotationally symmetric limit.
    (a-d) Band-structure of tangent three-fold fermion Eq.~\eqref{eq:H3ftangent} for different values of $\phi$ plotted for momenta between $\Gamma=(0,0,0)$ and $\pm R=\pm\pi(1,1,1)$.
    The central band (orange) disperses as $\phi$ moves away from $\pi/6$. (e) Injection trace at $T=0$ for $\mu=-0.2$ and $t=0.2$. The solid curves and markers in (e,f) show the angular integral in Appendix~\ref{app:threefoldLimit}. (f) The same curves continued to higher photon energies on a logarithmic frequency axis. In both panels the horizontal dashed lines give the exact high-frequency limits for the phases of the same colors, Eq.~\eqref{eq:threefoldLimit}.}
    \label{fig:CPGEmulti}
\end{figure}

Multiple band crossings, where more than two bands meet at a single point in energy-momentum space,
can be protected in chiral crystals, and carry a topological charge~\cite{manes2012,Berneviglecture,BradlynEA17,Chang2017,Tang2017,Bouhon2017,KramersWeyl}.
These crossings, known as multifold crossings or multifold fermions, realize higher-spin analogs of Weyl points in the following sense.
Weyl fermions are quasiparticles of effective spin $s=1/2$, and hence
their low-energy excitations are described by Hamiltonians of the form $H=\hbar v_F\mathbf{k}\cdot\mathbf{S}$, 
where $v_F$ is a Fermi velocity and the matrices $\mathbf{S}$ form a spin-$1/2$ representation of  
SU(2); i.e $\mathbf{S}=\boldsymbol{\sigma}$, the vector of Pauli matrices.
In multifold materials the $\mathbf{k}\cdot\mathbf{p}$ Hamiltonian near multifold crossings is of the form $H=\hbar v_F\mathbf{k}\cdot \mathbf{S}_{\phi}$, 
where $\mathbf{S}_{\phi}$ is a matrix vector depending on a material-specific parameter $\phi$. 
For specific values of $\phi$, $\phi=\phi_0$, the matrices $\mathbf{S}_{\phi_0}$ take the form of a rotationally symmetric higher-spin representation of SU(2). 
In such cases, the multifold fermions have an effective spin given by $\mathbf{S}_{\phi_0}$. 

Crystalline space-groups allow only four types of multifold crossings that carry a 
topological charge~\cite{manes2012,Berneviglecture,BradlynEA17,Chang2017,Tang2017,Bouhon2017,KramersWeyl}.
We have already encountered spin-$1/2$, or Weyl crossings.
These are crossings of two bands, with topological charges $C_1=-C_2=1$.
Three-fold crossings are crossings of three bands: two bands with topological charges $C_{1}=-C_{3}=2$, 
and one central band with trivial topological charge, $C_2=0$.
At the symmetric values of $\phi=\phi_0$ these realize a spin-1 fermion.
Four-fold multifold crossings have four bands, with topological charges $\left\lbrace \pm 1,\pm 3\right\rbrace$~\cite{BradlynEA17} 
or $\left\lbrace\pm 1,\pm 5\right\rbrace$~\cite{Alpin2023}.
At the symmetric values of $\phi=\phi_0$ these realize a spin-3/2 fermion.
Lastly, six-fold multifold fermions can be recast as two decoupled three-fold crossings~\cite{BradlynEA17,Flicker2018}.
Any crystalline realization is subject to the doubling theorem~\cite{NielNino81a,Nielsen1981B},
implying that multifold fermions appear in pairs, of vanishing total topological charge.


As an example we will calculate the trace of the injection current response tensor for a tangent-three-fold fermion, and its symmetric version,
the tangent-spin-1 fermion. 
The prescription we introduce here to define tangent-three-fold fermions 
can be readily extended to define the tangent counterpart of all types of chiral multifold crossings discussed above.

The low energy effective Hamiltonian of a single three-fold fermion can be written as
\begin{align}\label{eq:H3f}
H_{3f}\left(\phi,\boldsymbol{k}\right)= 2t \left(\begin{array}{ccc}
0 & e^{i\phi}k_{x} & e^{-i\phi}k_{y}\\
e^{-i\phi}k_{x} & 0 & e^{i\phi}k_{z}\\
e^{i\phi}k_{y} & e^{-i\phi}k_{z} & 0
\end{array}\right).
\end{align}
When $\phi=\pi/2 \mod \pi/3$, $H_{3f}(\phi_0)$ takes the form $H_{3f}(\phi_0) = \hbar v_F\mathbf{k} \cdot \mathbf{S}$, 
where $\hbar v_F=2t$ and the matrices $\mathbf{S}$ form a spin-1 representation of SU(2). 
At these special values of $\phi=\phi_0$ the linearized Hamiltonian has full rotational symmetry.
It is simple to define a tangent fermion version of such Hamiltonian using the replacement $k_i \to \tan(k_i/2)$:
\begin{widetext}
\begin{align}
	\label{eq:H3ftangent}
H_{t3f}\left(\phi,\boldsymbol{k}\right)= 2t \left(\begin{array}{ccc}
0 & e^{i\phi}\tan(k_x/2) & e^{-i\phi}\tan(k_y/2)\\
e^{-i\phi}\tan(k_x/2) & 0 & e^{i\phi}\tan(k_z/2)\\
e^{i\phi}\tan(k_y/2) & e^{-i\phi}\tan(k_z/2) & 0
\end{array}\right).
\end{align}
\end{widetext}
When $\phi=\phi_0$ this model defines the tangent-spin-1 Hamiltonian
\begin{equation}
	\label{eq:tangent-spin-1}
    h_{ts1}(\mathbf{k})= \sum_{a=1,2,3}2t\tan\left(\dfrac{k_a}{2}\right)S_{1,a},
\end{equation}
For the $\phi_0=\pi/2$ chirality used in the spin-1 response, the matrices in Eq.~\eqref{eq:H3ftangent} satisfy $[S_{1,a},S_{1,b}]=i\epsilon_{abc}S_{1,c}$.
The band-structure of Eq.~\eqref{eq:tangent-spin-1} for $t=0.2$ is shown in Fig.~\ref{fig:CPGE}(c).
The dashed line in Fig.~\ref{fig:CPGE}(c) is at $\mu=-0.2$ relative to the node, so $\Delta E=|\mu|=0.2$.
There is a single three-fold fermion at $\Gamma$, featuring two dispersing bands and a central, exactly flat band.

Upon calculating the trace $\beta(\omega)$ we observe a quantized trace, see the green curve in Fig.~\ref{fig:CPGE}(d).
The spin-1 plateau is $\beta(\omega)=-2\beta_0$ for $\hbar\omega>|\mu|$, at half the Weyl threshold for the same $\mu$.
The magnitude is explained by the fact that, in the threefold fermion case the trace is quantized to the topological charge 
of the dispersing bands~\cite{Flicker2018}, which carry charges $C_{1,3}=\pm2$~\cite{BradlynEA17}.
For $\mu<0$, the transition is from the occupied part of the lower dispersing band to the empty flat band. It first becomes allowed at $\hbar\omega=|\mu|$~\cite{Flicker2018}.

Like the tangent-Weyl fermion above, the quantization does not decay as the frequency increases.
Once again it contrasts lattice models with multifold fermions, such as those studied in Ref.~\cite{Flicker2018}. 
Once more, the sustained quantization as a function of frequency is a consequence of the absence of a doubler that cancels the multifold charge, 
as compared to the models in Ref.~\cite{Flicker2018}.

We conclude by studying the quantization corresponding to the less-symmetric tangent-three-fold model Eq.~\eqref{eq:H3ftangent}, i.e. 
when $\phi\neq \phi_0$.
In Ref.~\cite{Flicker2018} we showed that $\phi$ tilted the bands of a three-fold fermion. 
The effect of $\phi$ on the bands of Hamiltonian Eq.~\eqref{eq:H3ftangent} is shown in Fig.~\ref{fig:CPGEmulti}(a) to (d).
Upon deviating from $\phi_0$ the central band develops a singularity when $|k_i|=\pi$.
The central band tilts, which affects the region of optically allowed transitions.

Figure~\ref{fig:CPGEmulti}(e) shows how tilting the central band changes the frequency window of the quantized response~\cite{Flicker2018}. For $\phi=0.6$, the trace reaches $2\beta_0$ and stays there through $\hbar\omega=8|\mu|$. It begins to fall at $\hbar\omega\simeq9.8|\mu|$, when Pauli blocking removes part of a resonant surface. Panel (f) follows the crossover to the high-frequency limit. For arbitrary phase $\phi$, the high-frequency injection trace is
\begin{equation}
 \frac{\beta_\infty(\phi)}{\beta_0}
 \equiv \lim_{\omega\to\infty}\frac{\beta(\omega,\phi)}{\beta_0}
 =\frac{4}{\pi}\arcsin\!\big[\sin(3\phi)\big],
 \label{eq:threefoldLimit}
\end{equation}
where $\arcsin$ takes its principal value. Appendix~\ref{app:threefoldLimit} derives this result from the Berry flux of the occupied bands.
{Along each momentum direction in the linear three-fold model of Eq.~\eqref{eq:H3f}, the initial and final energies of a resonant transition scale with $\hbar\omega$, while their eigenstates depend only on direction. At charge neutrality ($\mu=0$) and $T=0$, each band pair therefore contributes Berry flux over the same set of directions at every $\omega>0$, giving $\beta(\omega,\phi)=\beta_\infty(\phi)$.}
For the four phases in Fig.~\ref{fig:CPGEmulti}, $\pi/6<\phi<\pi/3$, so $\beta_\infty/\beta_0=4-12\phi/\pi$. In particular, the $\phi=0.6$ curve approaches $1.7082\,\beta_0$ after its quantized plateau.

\section{Discussion and Conclusions}
\label{sec:conc}

Tangent fermions regularize Dirac and Weyl fermions on the lattice, and allow simulating 
responses that avoid contributions from fermion doublers~\cite{DonisVela2023,Beenakker2023,Zakharov2024,Zakharov2024b,Vela2024}. 
Here we focused on observables where the absence of doublers can be inferred by the anomalous values of quantized responses.
In two dimensions, we showed that the low-frequency optical Hall conductivity is half-quantized in units of $e^2/h$, a result which is forbidden by the fermion doubling theorem.
The full frequency dependence is captured by a closed analytical formula corresponding to a single massive Dirac fermion.
In three dimensions, we showed that tangent-Weyl fermions quantize the trace of the injection current response tensor, $\beta(\omega)$, to $-\beta_0$ at every frequency above the Pauli threshold $\hbar\omega=2|\mu|$, with $\beta_0=i\pi e^3/h^2$.
This effect is forbidden by the fermion doubling theorem, which guarantees that $\beta(\omega)$ vanishes at high frequencies in conventional lattice Weyl models.

We also generalized tangent-Weyl fermions to multiple band crossings, introducing tangent-multifold fermions.
Tangent-multifold fermions realize a single, chiral topological nodal degeneracy of more than two bands.
They have higher topological charge and, for rotationally symmetric choices of parameters, a higher effective spin compared to tangent-Weyl fermions.

For tangent three-fold fermions a quantized plateau can survive over a finite frequency window away from rotational symmetry. The high-frequency trace varies continuously with $\phi$ according to Eq.~\eqref{eq:threefoldLimit} and is generically noninteger in units of $\beta_0$.
{The tangent-fermion construction isolates a single three-fold node on the lattice and allowed us to compute its charge-neutral plateau height analytically for any $\phi$. A crystal tuned close to that node should approach this value when $\hbar\omega$ is large compared with $|\mu|$ and with thermal and disorder broadening, provided the resonant states remain in the linear regime and transitions involving other nodes or bands are negligible.}

The examples we put forward verify that the topological response of tangent fermions is anomalous.
In retrospect, it is noteworthy that tangent fermions realize a regularization of Dirac and Weyl fermions which anomalously quantizes physical responses.
As mentioned in the introduction, this is not guaranteed.
Different choices of regularization of Dirac and Weyl fermions can result in different physical properties, including the number of edge states, as seen in continuum theories~\cite{Tauber2022,Onuki2024}.

We finish by pointing out a few consequences and potentially interesting future research directions.
A consequence of the half-quantization of $\sigma_{xy}$ is that the Casimir effect between two-dimensional tangent-Dirac fermion plates should be quantized not to integers, 
as with ordinary Chern insulators~\cite{Tse2012,Rodriguez-Lopez2014}, but to fractions. 
The Casimir effect for two Chern insulator plates 
is determined by the product of their DC Hall conductivities~\cite{Tse2012,Rodriguez-Lopez2014}, 
which in the case of tangent fermions is half-quantized for each plate, as we showed here.
This observation could aid in clarifying the finite-frequency contribution of the surface Dirac states to the Casimir effect 
between two three-dimensional topological insulators~\cite{Grushin2011a,Grushin2011b}.

As a possible application of the present findings {Appendix~\ref{app:slab4d} tests the tangent-Weyl prediction on one
three-dimensional face of a four-dimensional Hall insulator. This system has a single Weyl fermion at its surface, and hence should present a quantized injection response. For the clean slab, the face-integrated trace reproduces the tangent-Weyl
plateau between the Pauli threshold and the bulk gap. The tangent model reproduces the plateau analytically, avoiding the layer projection and thickness convergence checks needed in a finite slab.}

The fate of the central flat band of the tangent-spin-1 fermion model subjected to strong electron-electron interactions is another interesting perspective for future work.
If interactions gap out this tangent-spin-1 fermion the resulting state is potentially topologically non-trivial.

While there is so far no evident way of realizing the tangent-Dirac, tangent-Weyl or tangent-multifold fermions in experiment, 
they present ample opportunities to understand anomalous behavior, especially that of topological surfaces.

\section*{Acknowledgments}
I thank A. D. Vela and C. Beenakker for introducing me to the topic of tangent fermions. I am thankful to J. H. Bardarson for encouraging me to write this manuscript, and to F. de Juan for useful discussions and comments on the manuscript.

\paragraph{Funding information}
This work was financed by the European Research Council (ERC) Consolidator grant under Grant Agreement No. 101042707 (TOPOMORPH).

\paragraph{AI tool usage disclosure} All the results in this paper, except those in Appendix~\ref{app:threefoldLimit} and Appendix~\ref{app:slab4d}, were derived before capable AI models were available. We used AI tools to check for typos and notational inconsistencies. An AI model found the asymptotic expression derived in Appendix B, which matched precisely the numerical results.
{An AI model derived and implemented the slab calculation in Appendix~\ref{app:slab4d} and generated its figure. The author remains responsible for all calculations.}

\begin{appendix}

\section{Analytical derivation of the quantization of the trace of the injection
current response tensor for a tangent-Weyl fermion}
\label{sec:appBerry}
In this Appendix we derive analytically the quantization of $\beta(\omega)$, the trace of the injection response tensor Eq.~\eqref{eq:betaij}, for tangent-Weyl fermions Eq.~\eqref{eq:tangentWeyl}, defined by Hamiltonian
\begin{equation}
	\label{eq:tangentWeylapp}
    h_{\mathrm{tW}}(\mathbf{k})= \sum_{a=x,y,z}2t\tan\left(\dfrac{k_a}{2}\right)\sigma_a \equiv \mathbf{h}\cdot\sigma .
\end{equation}
Its corresponding eigenvalues for bands $n=1,2$ are
\begin{equation}
	E_{\mathbf{k},1} = -|h|, \hspace{0.25cm} E_{\mathbf{k},2} = +|h|,
	\end{equation}
where
\begin{equation}
	|h|= \left[\sum_{a=x,y,z}4t^2\tan^2\left(\frac{k_a}{2}\right)\right]^{1/2}.
	\end{equation}
The injection current response tensor is defined as in Eq.~\eqref{eq:betaij}:
\begin{eqnarray}
	\label{eq:betaijapp}
\beta_{ab}(\omega)\!=\!\!\dfrac{\pi e^3}{\hbar V}\epsilon_{bcd}  \sum_{\mathbf{k},n,m} f^{\mathbf{k}}_{nm} \Delta^a_{\mathbf{k},mn} r^c_{\mathbf{k},nm} r^d_{\mathbf{k},mn} \delta(E_{\mathbf{k},mn}-\hbar\omega).\nonumber
\end{eqnarray}
with $\Delta^a_{\mathbf{k},mn}=\hbar^{-1}\partial_{k_a}(E_{\mathbf{k},m}-E_{\mathbf{k},n})$.
Using the vector
\begin{equation}
R^a_{nm} =  \epsilon_{abc}r^b_{nm} r^c_{mn},
\label{eq:R_nm}
\end{equation}
without implicit summation over $n,m$, and the sum rule 
\begin{equation}
	\Omega^c_{n}  = i  \sum_{m\neq n} R^c_{nm},
	\end{equation}
we may write the injection current response tensor trace as
%
\begin{equation}
	\label{eq:betaomapp}
\beta(\omega) =  -4\pi^2 \beta_0  \int \frac{d^3k}{(2\pi)^3}
\sum_{n,m} f_{nm}\partial_{k_a}E_{\mathbf{k},mn} \Omega^a_{n} 
\delta(\hbar\omega - E_{\mathbf{k},mn}),
\end{equation}
where the sum over $a$ is implied and $\beta_0=i\pi e^3/h^2$.
The Berry curvature for a tangent-Weyl fermion defined in Eq.~\eqref{eq:tangentWeylapp} 
is given, using Eq.~\eqref{eq:Berrygen}, by
\begin{eqnarray}
	\label{eq:Berrytangent}
    \Omega^a_2(\mathbf{k})&=&  -\dfrac{
	t^3}{|h|^3}\tan\left(\frac{k_a}{2}\right)
	\prod_{b\neq a} \sec^2\left(\frac{k_b}{2}\right)\\
	&=&
	\label{eq:Berrytangent2}
	-\dfrac{
		\hat{h}^a}{2|h|^2}
		t^2\prod_{b\neq a} \sec^2\left(\frac{k_b}{2}\right)\\
	& =& -\Omega^a_1(\mathbf{k}),
\end{eqnarray}
where we have defined the normalized vector 
\begin{equation}
\hat{h}^a=\frac{h^a}{|h|}, \hspace{0.25cm} h^a=2t\tan\left(\frac{k_a}{2}\right),
\end{equation}
from Eq.~\eqref{eq:tangentWeylapp}.

Tangent-Weyl fermions have two bands, so $n,m \in \lbrace 1,2 \rbrace$. 
Take $t>0$ and $\mu\geq 0$, with the chemical potential measured from the node. Consider the situation where we fill completely the first band $n=1$, and fill the second band $n=2$ up to $\mu$.
For positive frequency only the transition $1\to2$ contributes. Since $f_{12}\boldsymbol\Omega_1=f_{21}\boldsymbol\Omega_2$, Eq.~\eqref{eq:betaomapp} becomes
\begin{equation}
	\label{eq:betat21app}
\beta(\omega) =  -4\pi^2 \beta_0  \int \frac{d^3k}{(2\pi)^3}f_{21}\partial_{k_a}E_{\mathbf{k},21} \Omega^a_{2}
\delta(\hbar\omega - E_{\mathbf{k},21}).
\end{equation}
Now we can insert each of the necessary ingredients to calculate this trace.
The difference between Fermi functions is
\begin{eqnarray}
	f_{21}=f_2-f_1&=&\Theta(\mu-E_{2})-\Theta(-E_{1})\\
	&=&\Theta(\mu-|h|)-\Theta(|h|)\\
	&=&\Theta\left(\mu-\dfrac{\hbar\omega}{2}\right)-\Theta\left(\dfrac{\hbar\omega}{2}\right)\\
	\label{eq:fermisapp}
	&=&-\Theta(\hbar\omega-2\mu).
	\end{eqnarray}
In the third step we have used that the Dirac delta in Eq.~\eqref{eq:betat21app}, $\delta(\hbar\omega - E_{\mathbf{k},21}) = 
\delta(\hbar\omega - 2|h|)$, will impose that $\hbar \omega = 2|h|$.
Lastly, the difference between Fermi velocities is
\begin{equation}
	\label{eq:velsapp}
	\hbar\Delta_{\mathbf{k},21}^ a=\partial_{k_a}E_{\mathbf{k},21}=\dfrac{4t^2}{|h|}\sec^2\left(\dfrac{k_a}{2}\right)\tan\left(\dfrac{k_a}{2}\right) = 2t\sec^2\left(\dfrac{k_a}{2}\right) \hat{h}^a.
	\end{equation}
Inserting Eqs.~\eqref{eq:Berrytangent2}, \eqref{eq:fermisapp}, and \eqref{eq:velsapp} into Eq.~\eqref{eq:betat21app} we arrive at
\begin{widetext}
\begin{equation}
	\label{eq:betat21appcont0}
\beta(\omega) =  -4\pi^2 \beta_0  \Theta(\hbar\omega-2\mu)
\int \frac{d^3k}{(2\pi)^3} \left[t^3\prod_{b=x,y,z} \sec^2\left(\frac{k_b}{2}\right)\right]
\dfrac{
	\hat{h}^a\hat{h}^a}{|h|^2}
\delta(\hbar\omega - 2|h|),
\end{equation}
\end{widetext}
with implicit sum over $a=x,y,z$.
We notice that the change of integration measure $d^3h=t^3\prod_{b} \sec^2\left(\frac{k_b}{2}\right)d^3k$ conveniently allows
us to rewrite the integral over $d^3k$ as a simpler integral over $d^3h$. In spherical coordinates, it reads
\begin{eqnarray}
	\label{eq:betat21appcont1}
		\beta(\omega)&=&
		-4\pi^2 
		\Theta(\hbar\omega-2\mu)
	\beta_0  \int \frac{|h|^2d|h|d\Omega }{(2\pi)^3} \dfrac{\hat{h}^a\hat{h}^a}{|h|^2}\delta(\hbar\omega - 2|h|). \nonumber
\end{eqnarray}
Using that $\sum_a\hat{h}^a\hat{h}^a=1$ and canceling $|h|^2$ factors we can evaluate the integral as:
\begin{eqnarray}
	\label{eq:betat21appcont2}
		\beta(\omega)&=&
		-4\pi^2 
		\Theta(\hbar\omega-2\mu)
	\beta_0  \int \frac{d|h|d\Omega }{(2\pi)^3} \delta(\hbar\omega - 2|h|)\nonumber
	\\
	 &=&  -2\pi^2 \Theta(\hbar\omega-2\mu)
	\beta_0  \int \frac{d\Omega }{(2\pi)^3} \\
&=& -\Theta(\hbar\omega-2\mu)\beta_0.
\end{eqnarray}
Hence, for $\hbar\omega>2\mu$, the trace is quantized to $-\beta_0$, as we find numerically in Fig.~\ref{fig:CPGE}(d).

\begingroup
\section{High-frequency trace of a tangent three-fold fermion}
\label{app:threefoldLimit}

We calculate the high-frequency limit at fixed chemical potential $\mu$, measured
from the crossing, for $T=0$ and $t>0$.

The change of variables $q_a=2t\tan(k_a/2)$ maps the open Brillouin zone onto
$\mathbb R^3$ and preserves the Berry flux through each resonant surface.
The Hamiltonian~\eqref{eq:H3ftangent} is linear in $\mathbf q$. Along a direction
$\hat{\mathbf q}=\mathbf q/|\mathbf q|$, the eigenvectors are fixed and the energies
are $E_n=|\mathbf q|\,\epsilon_n(\hat{\mathbf q})$. For a transition from band $n$
to a higher band $m$, write $\epsilon_{mn}=\epsilon_m-\epsilon_n$.
A photon of energy $\hbar\omega$ selects the point
$|\mathbf q|=\hbar\omega/\epsilon_{mn}$ on this ray. The energy of band $j$
at that point is $E_j^{(mn)}=\hbar\omega\,\epsilon_j/\epsilon_{mn}$.

On the unit sphere let $\mathbf v_{nm}=\langle n|\nabla_{\mathbf q}H|m\rangle$.
The contribution of band $m$ to the Berry curvature of band $n$ is
$\boldsymbol\Omega_{nm}=i\,\mathbf v_{nm}\times\mathbf v_{mn}/\epsilon_{mn}^2$.
It points along the ray because $\hat{\mathbf q}\cdot\nabla_{\mathbf q}H
=H(\hat{\mathbf q})$ has zero interband matrix elements. Away from the unit
sphere the curvature scales as $1/|\mathbf q|^2$. Its flux through the resonant
surface therefore depends only on the solid angle $d\Omega$~\cite{Flicker2018}.
With $f(E)=\Theta(\mu-E)$, the injection trace becomes
\begin{equation}
\label{eq:threefoldAngular}
 \frac{\beta(\omega)}{\beta_0}
 =-\frac{1}{2\pi}\sum_{n<m}\int_{S^2}
  \big[f(E_n^{(mn)})-f(E_m^{(mn)})\big]\,
  \hat{\mathbf q}\cdot\boldsymbol\Omega_{nm}\,d\Omega .
\end{equation}
The occupation difference is one when the lower state is filled and the upper
state is empty. This expression gives the solid curves in Fig.~\ref{fig:CPGEmulti}(e,f).

The resonant energy $E_j^{(mn)}$ grows in
magnitude with $\omega$. Eventually every negative-energy band is filled and
every positive-energy band is empty. We can thus sum the Berry curvature of
the filled bands. Contributions between two filled bands cancel in pairs
because $\boldsymbol\Omega_{nm}=-\boldsymbol\Omega_{mn}$. The high-frequency
trace in units of $\beta_0$, defined in Eq.~\eqref{eq:threefoldLimit}, is
therefore the total outward Berry flux of the filled bands times $-1/(2\pi)$.

To identify the filled bands, observe that the lowest energy is negative and
the highest is positive because $H$ is traceless. The determinant, the product
of all three energies, then has the opposite sign to the middle-band energy.
Equation~\eqref{eq:H3ftangent} gives
\begin{equation}
 \det H(\hat{\mathbf q})=2\hat q_x\hat q_y\hat q_z\cos(3\phi).
\end{equation}
For $\cos(3\phi)\ne0$, the middle band changes sign across each coordinate
plane. These planes cut the sphere into eight spherical triangles (octants).
Within each triangle the same bands are filled.

Each triangle contributes the same flux. For example, reversing $\hat q_x$
and $\hat q_y$ is a rotation by $\pi$ about $z$. In the Hamiltonian this
only changes the sign of the first basis orbital, so the rotated triangle
has the same flux. Rotations of this kind relate four triangles.
The other four are their antipodes. Since $H(-\hat{\mathbf q})=-H(\hat{\mathbf q})$,
the filled eigenstates on an antipodal triangle are the empty eigenstates on
the original one. The empty bands carry the opposite flux to the filled bands
because the curvature summed over all bands vanishes. The antipodal map also
reverses the orientation of the triangle. Together these two sign reversals
give the same outward flux on the two triangles.

Consider the triangle with all three coordinates positive. Write
$s=\operatorname{sgn}[\cos(3\phi)]$. For $s=+1$ the upper band is the only
empty band, so the filled bands carry minus its flux. For $s=-1$ the lower
band is the only filled band and carries all the occupied flux. Thus if
$\Phi_s$ is the flux of the upper band for $s=+1$ or the lower band for
$s=-1$, the filled-band flux is $-s\Phi_s$.

To obtain $\Phi_s$, we follow this band once around the boundary of the
triangle, from $+\hat x$ to $+\hat y$ to $+\hat z$ and back to $+\hat x$.
The phase acquired under parallel transport equals the outward Berry flux
modulo $2\pi$ by Stokes' theorem. To read off this phase, set $\theta=3\phi$
and change orbital basis by $U=\mathrm{diag}(e^{i\phi},1,e^{-i\phi})$.
Since $U$ is independent of momentum, it preserves the Berry connection.
On the unit sphere the Hamiltonian in this basis is
\begin{equation}
 U^\dagger H(\hat{\mathbf q})U=
 \begin{pmatrix}
 0 & \hat q_x & e^{-i\theta}\hat q_y\\
 \hat q_x & 0 & \hat q_z\\
 e^{i\theta}\hat q_y & \hat q_z & 0
 \end{pmatrix}.
\end{equation}
Only the hopping proportional to $\hat q_y$ carries a phase.

Start at $+\hat x$ in the state $(1,s,0)^T/\sqrt{2}$. Along the first edge,
$\hat{\mathbf q}=(\cos\alpha,\sin\alpha,0)$, the normalized eigenstate is
$\psi(\alpha)=(1,s\cos\alpha,s e^{i\theta}\sin\alpha)^T/\sqrt{2}$.
As $\alpha$ runs from $0$ to $\pi/2$, the first component stays fixed and
$\langle\psi|\partial_\alpha\psi\rangle=0$. This choice parallel transports
the state to $+\hat y$. On the next edge we hold the third component fixed,
and on the last edge we hold the second component fixed. In each case the
other two amplitudes vary as a sine and cosine with fixed phases, so the
Berry connection again vanishes along the edge. The orbital amplitudes at
successive vertices of the loop in Fig.~\ref{fig:octantTransport} are therefore
\begin{equation}\label{eq:octantTransport}
 \frac{1}{\sqrt{2}}\begin{pmatrix}1\\s\\0\end{pmatrix}
 \xrightarrow{x\to y}
 \frac{1}{\sqrt{2}}\begin{pmatrix}1\\0\\s e^{i\theta}\end{pmatrix}
 \xrightarrow{y\to z}
 \frac{1}{\sqrt{2}}\begin{pmatrix}0\\e^{i\theta}\\s e^{i\theta}\end{pmatrix}
 \xrightarrow{z\to x}
 \frac{s e^{i\theta}}{\sqrt{2}}\begin{pmatrix}1\\s\\0\end{pmatrix}.
\end{equation}
\begin{figure}
 \centering
 \includegraphics[width=0.82\columnwidth]{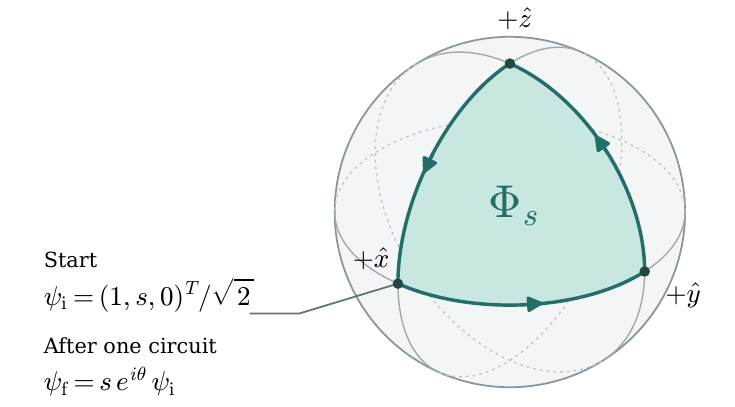}
 \caption{Parallel transport on the sphere of momentum directions $\hat{\mathbf q}$.
 The arrows follow the states in Eq.~\eqref{eq:octantTransport} around the positive octant.
 The shaded triangle carries outward Berry flux $\Phi_s$. On returning to $+\hat x$,
 the state has acquired the phase factor $e^{i\Phi_s}=s e^{i\theta}$, with $\theta=3\phi$.}
 \label{fig:octantTransport}
\end{figure}
The first and last columns of Eq.~\eqref{eq:octantTransport} describe the state
at the same momentum, $+\hat x$. Since the state was parallel transported on
each edge, the phase of the overlap $\langle\psi_{\rm i}|\psi_{\rm f}\rangle$
is the Berry phase of the loop. By Stokes' theorem this phase equals the
outward flux $\Phi_s$ modulo $2\pi$. Reading the scalar factor from the last
column therefore gives
\[
 e^{i\Phi_s}=\langle\psi_{\rm i}|\psi_{\rm f}\rangle=s e^{i\theta}.
\]

To determine the flux itself, write $\theta=\ell\pi+\delta$, choosing
$\ell\pi$ as the nearest multiple of $\pi$, so $|\delta|<\pi/2$.
Then $\cos\theta=(-1)^\ell\cos\delta$ gives $s=(-1)^\ell$, and the two
factors of $(-1)^\ell$ in $s e^{i\theta}$ cancel. Thus
$\Phi_s=\delta+2\pi N$ for some integer $N$.
At $\delta=0$ the hopping factors $e^{\pm i\theta}$ in
$U^\dagger H(\hat{\mathbf q})U$ both equal $(-1)^\ell$. The matrix is
then real throughout the triangle. Its isolated band admits real normalized
eigenvectors there, so its Berry curvature and flux vanish. This fixes $N=0$
at $\delta=0$. The band stays isolated as $\delta$ varies within the interval,
so its flux is continuous and $N$ stays zero.

The flux of the filled bands in one triangle is consequently $-s\Phi_s=-s\delta$.
To express it in terms of $\phi$, observe that
$\sin(3\phi)=\sin(\ell\pi+\delta)=(-1)^\ell\sin\delta=\sin(s\delta)$.
Since $s\delta$ lies in the principal range of the inverse sine,
$\arcsin[\sin(3\phi)]=s\delta$. Multiplying by eight triangles and
by $-1/(2\pi)$ gives the high-frequency trace,
\begin{equation*}
 \frac{\beta_\infty(\phi)}{\beta_0}
 \equiv \lim_{\omega\to\infty}\frac{\beta(\omega,\phi)}{\beta_0}
 =\frac{4}{\pi}\arcsin\!\big[\sin(3\phi)\big],
 \tag{\ref*{eq:threefoldLimit}}
\end{equation*}
where $\arcsin$ takes its principal value. At $\cos(3\phi)=0$ the middle band is flat and has zero Berry curvature. 
Filling or emptying it gives the same spin-1 limit, $2\beta_0$ at $\phi=\pi/6$
and $-2\beta_0$ at $\phi=\pi/2$. 
\endgroup

\ifslabappendix
\input{appendix_4d_surface}
\fi
\end{appendix}

\bibliography{biblio_tangent.bib}

\end{document}

%% file: appendix_4d_surface.tex
\section{Surface injection current of a 4D Hall insulator}
\label{app:slab4d}

\begin{figure}
 \centering
 \includegraphics[width=\columnwidth]{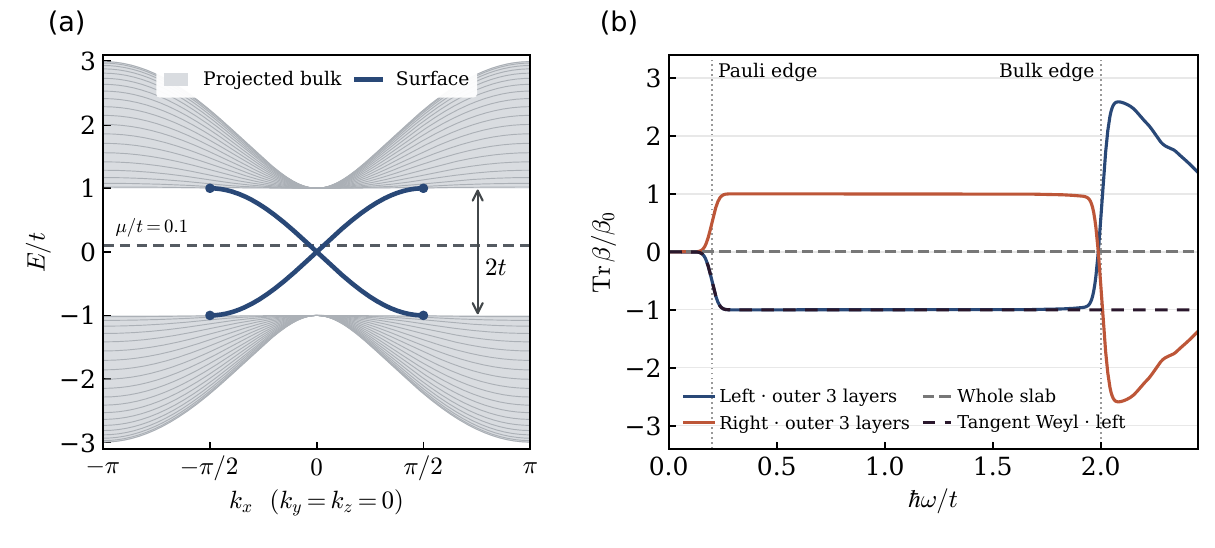}
 \caption{Surface Weyl cone and injection trace of the four-dimensional slab.
 (a) Half-space surface dispersion (blue) along $k_y=k_z=0$.
 The shading spans the bulk energies obtained by varying $k_4$ at each $k_x$.
 The horizontal dashed line marks $E=\mu=0.1t$. Thin gray lines are the
 eigenvalues of the $L=20$ slab. The dots mark the
 surface--bulk merger, and the arrow spans the direct bulk gap.
 (b) Injection trace measured in the outer three layers of each face and in
 the whole slab for uniform illumination, $T=0$ and $\mu=0.1t$.
 The dashed tangent-Weyl curve has the chirality of the left face. The two
 vertical lines mark $\hbar\omega=2|\mu|$ and $2t$. All response curves have
 the same Gaussian energy resolution, $0.025t$ (standard deviation).}
 \label{fig:slab4d}
\end{figure}

Figure~\ref{fig:slab4d} compares the injection trace of a tangent-Weyl fermion
with that of a surface Weyl cone in a four-dimensional Hall insulator.
We take the chemical potential relative to each node and use the optical
field ordering of Eq.~\eqref{eq:injection}.

Consider a four-dimensional Wilson--Dirac lattice Hamiltonian~\cite{Qi2008}
with lattice spacing one and hopping $t>0$,
\begin{equation}
 \frac{H(\mathbf k,k_4)}{t}
 =\tau_z\sum_{i=1}^3\sigma_i\sin k_i+\tau_y\sin k_4+
 \tau_x\left[m+\sum_{a=1}^4(1-\cos k_a)\right].
 \label{eq:slab4dH}
\end{equation}
The Pauli matrices $\tau_i$ and $\sigma_i$ act on independent degrees of
freedom. We choose $m=-1$, for which only the mass at the zone center is
inverted relative to $m>0$ and the bulk second Chern number has magnitude one.
We retain translation symmetry in $\mathbf k=(k_x,k_y,k_z)$ and terminate
the hopping along the fourth direction after $L$ layers. 
Figure~\ref{fig:slab4d}(a) shows the spectrum for $L=20$ and $m=-1$,
with open ends and no added surface potential. We plot $E/t$ along
$-\pi\le k_x\le\pi$ at $k_y=k_z=0$, taking the surface node as the
energy origin. The chemical potential for the optical calculation is $\mu=0.1t$.


The optical field is uniform across the slab and polarized in the three
periodic directions. Its vertices are $V_i=\partial H_{\rm slab}/\partial k_i$.
To collect current in a set of layers $\mathcal L$, let $P_{\mathcal L}$
project onto their orbitals. The corresponding current vertex, with the
common charge and $\hbar$ factors absorbed in the normalization, is
$J_i=\{P_{\mathcal L},V_i\}/2=P_{\mathcal L}V_i$ because the in-plane
velocity acts within each layer. Only the measured current carries this
projector. We report sheet injection rates per unit three-dimensional
boundary volume.

To derive the layer-resolved trace, set $a=b=i$ in Eq.~\eqref{eq:betaij}
and sum over $i$. Relabel the initial band $m$ and the final band $n$.
At $T=0$ and $\omega>0$, absorption requires $E_m<\mu<E_n$, so
$f_m-f_n=1$ and $E_{nm}=E_n-E_m=\hbar\omega$ on resonance.
Differentiating $H_{\rm slab}|n\rangle=E_n|n\rangle$ gives the interband
identity $r^j_{mn}=i(V_j)_{mn}/E_{nm}$. Hence the optical product is
$r^j_{mn}r^k_{nm}=(V_j)_{mn}(V_k)_{mn}^*/E_{nm}^2$.

For the total current, $\hbar\Delta^i_{nm}=\partial_{k_i}E_n-\partial_{k_i}E_m$
is the difference of the final and initial expectations of $V_i$.
Measuring the current in $\mathcal L$ replaces $V_i$ by $J_i$ in this
difference. Each slab energy is twofold degenerate at generic $\mathbf k$.
At fixed $\mathbf k$, let $|n,1\rangle$ and $|n,2\rangle$ be orthonormal
slab eigenstates of energy $E_n$. The projector onto this doublet is
$\Pi_n=\sum_{\alpha=1}^2 |n,\alpha\rangle\langle n,\alpha|$.
Define $\Pi_m$ in the same way for the occupied doublet, with states
$|m,\lambda\rangle$, $\lambda=1,2$.
The optical block $A_j=\Pi_m V_j\Pi_n$ has matrix elements
\[
 (A_j)_{\lambda\alpha}=\langle m,\lambda|V_j|n,\alpha\rangle,\qquad
 (A_j^\dagger)_{\alpha\lambda}=\langle n,\alpha|V_j|m,\lambda\rangle .
\]
Thus $A_j$ and $A_j^\dagger$ are the $2\times2$ blocks corresponding to
the interband matrix elements $(V_j)_{mn}$ and $(V_j)_{nm}$, respectively.
For each measured direction $i$, we choose the two states $|n,\alpha\rangle$
to diagonalize the current $J_i^n=\Pi_n J_i\Pi_n$ within the final
doublet, and the two states $|m,\lambda\rangle$ to diagonalize
$J_i^m=\Pi_m J_i\Pi_m$ within the initial doublet. Denote their
current eigenvalues by $j^n_\alpha$ and $j^m_\lambda$, respectively.
For an excitation $\lambda\to\alpha$, the layer-resolved velocity change
is $(j^n_\alpha-j^m_\lambda)/\hbar$. Summing over the two doublets gives
the numerator of the transition weight,
\[
 \sum_{\alpha,\lambda}(j^n_\alpha-j^m_\lambda)
 (A_j)_{\lambda\alpha}(A_k)^*_{\lambda\alpha}
 ={\rm tr}(J_i^n A_k^\dagger A_j)-{\rm tr}(J_i^m A_j A_k^\dagger).
\]
The traces on the right are invariant under independent basis rotations in
the two doublets, so each direction $i$ can use its own current eigenstates.
Exchanging $j$ and $k$ complex conjugates this expression, so contraction
with $\epsilon_{ijk}$ gives $2i$ times its imaginary part for each cyclic
$(i,j,k)$. Using $V^{-1}\sum_{\mathbf k}\to\int_{\rm BZ}d^3k/(2\pi)^3$
for the periodic directions and dividing by $\beta_0=i\pi e^3/h^2$ gives
the prefactor $(2i\pi e^3)/[\hbar^2(2\pi)^3\beta_0]=1/\pi$. The resulting
spatial trace $\beta_{\mathcal L}=\sum_i\beta^{\mathcal L}_{ii}$ is
\begin{equation}
 \frac{\beta_{\mathcal L}(\omega)}{\beta_0}
 =\frac{1}{\pi}\int_{\rm BZ}d^3k\!
 \sum_{E_m<\mu<E_n}\frac{\delta(E_{nm}-\hbar\omega)}{E_{nm}^2}
 \sum_{(i,j,k)\,{\rm cyclic}}\!
 {\rm Im}\!\left[
 {\rm tr}(J_i^n A_k^\dagger A_j)-{\rm tr}(J_i^m A_j A_k^\dagger)
 \right].
 \label{eq:slab4dInjection}
\end{equation}
For $P_{\mathcal L}=1$ and nondegenerate bands the matrix traces reduce to
$\hbar\Delta^i_{nm}(V_j)_{mn}(V_k)^*_{mn}$, recovering the spatial trace
of Eq.~\eqref{eq:betaij}~\cite{deJuan17}.

We evaluated Eq.~\eqref{eq:slab4dInjection} on the cubic symmetry wedge,
using $(k_x,k_y,k_z)=\pi(u,uv,uvw)$, $0<u,v,w<1$, and a
$640\times24\times24$ midpoint grid with Jacobian $\pi^3u^2v$.
We summed the 48 equivalent wedges, binned the transition energies in
intervals of $0.005t$, and applied the Gaussian resolution of
Fig.~\ref{fig:slab4d}(b). Averaged over $0.3<\hbar\omega/t<1.4$, the left
three-layer trace is $-1.00035\,\beta_0$. A 12-layer topological slab reproduces the plateau,
whereas a slab with trivial mass $m=+1$ has zero response in this window.